\documentclass[11pt,a4paper,reqno]{amsart}
\usepackage[textwidth=150mm,textheight=225mm,centering]{geometry}
\usepackage[T1]{fontenc}
\usepackage[utf8]{inputenc}
\usepackage{lmodern}
\usepackage{amsmath,amssymb,amsthm,booktabs,tikz,etoolbox,cite}
\usepackage[hidelinks]{hyperref}
\hypersetup{pdfauthor={S. N. Lakaev, M. O. Akhmadova, Sh. B. Akhmatova},
 pdftitle={Threshold Resonances and Eigenvalue Bifurcations for Two-Particle Schrodinger Operators on the One-Dimensional Lattice}}
\makeatletter
\patchcmd{\section}{\scshape}{\bfseries}{}{}
\renewcommand{\@captionheadfont}{\bfseries}
\AtBeginEnvironment{thebibliography}{\raggedright}
\makeatother
\numberwithin{equation}{section}
\newtheorem{theorem}{Theorem}[section]
\newtheorem{lemma}[theorem]{Lemma}
\newtheorem{proposition}[theorem]{Proposition}
\newtheorem{corollary}[theorem]{Corollary}
\newtheorem{mainthm}{Theorem}
\theoremstyle{definition}
\newtheorem{definition}[theorem]{Definition}
\newtheorem{remark}[theorem]{Remark}
\newtheorem{example}[theorem]{Example}
\newcommand{\RR}{\mathbb R}
\newcommand{\ZZ}{\mathbb Z}

\newcommand{\bmu}{\boldsymbol\mu}
\newcommand{\diag}{\operatorname{diag}}
\newcommand{\Ker}{\operatorname{Ker}}
\newcommand{\sgn}{\operatorname{sgn}}
\newcommand{\Dbl}{\mathcal D}
\definecolor{cA}{HTML}{1F5FA8}
\definecolor{cB}{HTML}{C2571A}
\title[Threshold resonances and eigenvalue bifurcations]{Threshold Resonances and Eigenvalue Bifurcations for Two-Particle Schr\"odinger Operators on the One-Dimensional Lattice}
\author{Saidakhmat N. Lakaev}
\address{Samarkand State University named after Sharof Rashidov,
15 University Boulevard, Samarkand 140104, Uzbekistan}
\address{V.I. Romanovskiy Institute of Mathematics, Uzbekistan Academy of
Sciences, 9 University Street, Tashkent 100174, Uzbekistan}
\email{slakaev@mail.ru}
\author{Mukhayyo O. Akhmadova}
\address{Samarkand State University named after Sharof Rashidov,
15 University Boulevard, Samarkand 140104, Uzbekistan}
\address{V.I. Romanovskiy Institute of Mathematics, Uzbekistan Academy of
Sciences, 9 University Street, Tashkent 100174, Uzbekistan}
\email{mukhayyo.akhmadova@mail.ru}
\thanks{Corresponding author: Mukhayyo O. Akhmadova, mukhayyo.akhmadova@mail.ru}
\author{Shakhnoza B. Akhmatova}
\address{Samarkand State University named after Sharof Rashidov,
15 University Boulevard, Samarkand 140104, Uzbekistan}
\email{shakhnoza\_a1@mail.ru}
\subjclass[2020]{Primary 47A75, 81Q10; Secondary 47B36, 47A55, 81Q15}
\keywords{Two-boson lattice Hamiltonian, threshold resonance, Jacobi matrix,
matrix inertia, eigenvalue bifurcation, critical surface}
\begin{document}
\begin{abstract}
We consider two identical bosons on $\ZZ$ with interactions of arbitrary
sign at separations zero, one and two. We characterize all couplings
for which both edges of the essential spectral band are resonant.
At zero total quasimomentum the nonzero solutions form an ellipse
in reciprocal coupling coordinates with six points removed. Each arc
lies in a different mixed-sign octant. Along each arc the two critical
surfaces intersect transversely and exactly one bound state is present.
For these fixed couplings every nonzero total quasimomentum gives
three exterior eigenvalues, counted with multiplicity. We compute the
leading coefficients of the quadratic detachment law for transverse
changes of the couplings and the quartic law for small quasimomentum.
For nonzero interactions of zero spatial sum, bound states occur on
both sides of the band at every strength. Their distances from the
two edges have the same leading term in the weak-coupling limit.
A single tridiagonal matrix encodes both thresholds.
\end{abstract}
\maketitle

\section{Introduction}\label{sec:intro}

\subsection{The question}
On a lattice the kinetic energy is bounded. Two particles can therefore be
bound by repulsion as well as by attraction, and repulsively bound pairs have
been observed with ultracold atoms in optical lattices \cite{Winkler2006};
see \cite{Jaksch1998,Bloch2005,Mattis1986} for the physical background. For a fixed total quasimomentum the free pair has a bounded
energy band. Except at the flat fibre, its two endpoints give distinct
thresholds. A bounded solution at one endpoint need not imply a
bounded solution at the other. We ask when a single interaction
produces both threshold resonances.

We consider two identical bosons on $\ZZ$ that interact at distances $0$, $1$ and $2$ with
strengths $\bmu=(\mu_1,\mu_2,\mu_3)\in\RR^3$, and ask two questions.
\begin{enumerate}
\item For which $\bmu$ are both edges resonant, and how many bound states are then present?
\item How fast does a bound state leave a resonant edge when the interaction, or the total
quasimomentum $K$ of the pair, is changed?
\end{enumerate}
Within this family all three couplings must be nonzero for a
nontrivial simultaneous resonance. The free interaction is an
isolated exception. Its two critical surfaces are tangent, and the
common tangent plane consists of interactions with zero spatial sum.

\subsection{Main results}
Let $H_{\bmu}(K)$, $K\in(-\pi,\pi]$, be the fibre of the two-particle Hamiltonian at total
quasimomentum $K$, and let $c_K=\cos(K/2)$. Its essential spectrum is
$[4-4c_K,\,4+4c_K]$. We write $n_-(\bmu;K)$ and $n_+(\bmu;K)$ for the numbers of
eigenvalues below and above it, counted with multiplicity, and $n_\pm(\bmu)=n_\pm(\bmu;0)$. For $K\neq\pi$ one has
\begin{equation}\label{eq:scalingintro}
H_{\bmu}(K)=4(1-c_K)I+c_K\,H_{\bmu/c_K}(0),
\end{equation}
so every such fibre is, up to an affine change of the energy, the fibre $K=0$ with the couplings
$\bmu/c_K$. At $K=0$ the edges are $0$ and $8$.
At either endpoint a resonance means a nonzero bounded solution
of the fibre equation which is not square summable. At $K=\pi$
the band collapses to one point, and we count eigenvalues directly.
Consider the polynomials
\begin{equation}\label{eq:P}
P_\mp(\bmu)=\mu_1\mu_2\mu_3\pm2(\mu_1\mu_2+2\mu_1\mu_3+2\mu_2\mu_3)+4(\mu_1+2\mu_2+2\mu_3)
\end{equation}
(upper sign for $P_-$) and the surfaces $\Gamma_\mp=\{P_\mp=0\}$. For $K=0$ the lower edge is a
threshold resonance if and only if $\bmu\in\Gamma_-$, and the upper edge if and only if
$\bmu\in\Gamma_+$ (Proposition~\ref{prop:count}). We call $\bmu$ \emph{doubly resonant} if
$\bmu\in\Dbl:=\Gamma_-\cap\Gamma_+$. The free operator, $\bmu=0$, is doubly resonant.

\begin{mainthm}[Two resonant edges]\label{thm:double}
Let $K=0$.
\begin{enumerate}
\item The nonzero doubly resonant couplings are the points
\begin{equation}\label{eq:curve}
\bmu(\theta)=\Bigl(-\frac{4}{\sin\theta+\cos\theta},\ \frac{2}{\sin\theta},\
\frac{2}{\cos\theta-\sin\theta}\Bigr),\quad
\theta\in[0,2\pi)\setminus\{0,\tfrac\pi4,\tfrac{3\pi}4,\pi,\tfrac{5\pi}4,\tfrac{7\pi}4\}.
\end{equation}
They form six smooth curves. Each of the six open octants of $\RR^3$ in which the coordinates do not
all have the same sign contains exactly one of them.
\item At every point of these curves exactly one eigenvalue lies outside the essential spectrum:
$(n_-,n_+)=(1,0)$ if two of the couplings are negative, and $(n_-,n_+)=(0,1)$ if two of them are positive.
\item At every point of these curves $\Gamma_-$ and $\Gamma_+$ intersect transversally.
\item At every point of these curves $|\mu_1|\ge2\sqrt2$, $|\mu_2|\ge2$ and
$|\mu_3|\ge\sqrt2$. So the origin is an isolated point of $\Dbl$; the two surfaces are tangent there.
\end{enumerate}
\end{mainthm}
By \eqref{eq:scalingintro}, for $K\ne\pi$ the couplings for which both edges of $H_{\bmu}(K)$ are resonant are
those of Theorem~\ref{thm:double} multiplied by $c_K$, with the same numbers of eigenvalues.
The rates are expressed through the matrices
\begin{equation}\label{eq:Tpm}
T(1;\bmu)=\begin{pmatrix}\mu_1+4&-2\sqrt2&0\\-2\sqrt2&\mu_2+4&-2\\0&-2&\mu_3+2\end{pmatrix},\quad
T(-1;\bmu)=\begin{pmatrix}\mu_1-4&-2\sqrt2&0\\-2\sqrt2&\mu_2-4&-2\\0&-2&\mu_3-2\end{pmatrix},
\end{equation}
whose determinants are $P_-(\bmu)$ and $P_+(\bmu)$.

\begin{mainthm}[Change of the couplings]\label{thm:t}
Let $K\in(-\pi,\pi)$, $c=c_K$, and let the lower (upper) edge of $H_{\bmu}(K)$ be resonant. Let $q$ be a real unit
vector in the kernel of $T(1;\bmu/c)$ (of $T(-1;\bmu/c)$); this kernel is one-dimensional and $q_3\ne0$. Let
$h\in\RR^3$ and $\alpha=h_1q_1^2+h_2q_2^2+h_3q_3^2\ne0$. If $t$ is small and $t\alpha<0$
$(t\alpha>0)$, then $H_{\bmu+th}(K)$ has exactly one eigenvalue near this edge outside the
essential spectrum, at distance
\begin{equation}\label{eq:tlaw}
\frac{\alpha^2}{2c\,q_3^4}\,t^2+O(|t|^3).
\end{equation}
If $t$ is small and has the opposite sign, there is no such eigenvalue.
\end{mainthm}

\begin{mainthm}[Change of the quasimomentum]\label{thm:K}
Let $\bmu\neq0$, let an edge of $H_{\bmu}(0)$ be resonant, let $q$ be as in Theorem~\ref{thm:t} with $K=0$, and
put $\delta=|\mu_1q_1^2+\mu_2q_2^2+\mu_3q_3^2|$. Then $\delta>0$, and for all small $K\ne0$ the operator
$H_{\bmu}(K)$ has exactly one eigenvalue near this edge outside the essential spectrum, at distance
\begin{equation}\label{eq:K4}
\frac{\delta^2}{128\,q_3^4}\,K^4+O(K^6).
\end{equation}
If both edges of $H_{\bmu}(0)$ are resonant, then $H_{\bmu}(K)$ has exactly three eigenvalues
outside the essential spectrum, counted with multiplicity, for every $K$ with $0<|K|\le\pi$.
\end{mainthm}
For fixed nonzero doubly resonant couplings, a small change of
quasimomentum thus creates two weakly bound states simultaneously.
The original bound state stays separated from the band. At $K=\pi$
the three exterior eigenvalues need not be distinct. Indeed, choosing $\cos\theta=2\sin\theta$ in
\eqref{eq:curve} gives $\mu_2=\mu_3$, hence a repeated entry in
\eqref{eq:flat}.

A different fourth-order law holds at the isolated free point.
For $h\ne0$ satisfying $h_1+2h_2+2h_3=0$ and fixed $c_K>0$,
both exterior distances for the interaction $th$ have leading term
\[
 \frac{\bigl((h_2+h_3)^2+h_3^2\bigr)^2}{8c_K^3}\,t^4
 \qquad(t\to0).
\]
Corollary~\ref{cor:weak} gives the count at every strength, and
Corollary~\ref{cor:quartic} proves the expansion.

\subsection{Relation to earlier results}\label{sec:new}
The counts at $K=0$ were obtained off the critical surfaces in
\cite{LakaevAkhmadova2023} and on them in
\cite{LakaevAkhmadovaAkhmatova2026} by studying the Fredholm
determinant. For interactions of arbitrary finite range, Lakaev
and Makarov \cite{LakaevMakarov2026} used the Jost function to
count eigenvalues and identify threshold resonances.
Here we use the inertia of two endpoint matrices to study the
intersection of the critical surfaces. Dividing their equations by
the product of the couplings reduces the intersection to a plane
section of a quadric. The same matrix reduction determines on which
side of a threshold an eigenvalue appears and how quickly it separates
from the band.

\subsection{Other related work}
Weakly coupled bound states and coupling-constant thresholds in the continuum were studied in
\cite{Simon1976,Klaus1977,KlausSimon1980}, and threshold resonances in \cite{JensenKato1979}. Theorem~\ref{thm:t} is
a lattice counterpart of the quadratic law in one dimension. On lattices, the creation of eigenvalues by a change of the quasimomentum was
found in \cite{ALMM2006} and studied further in \cite{LakaevBachPedra2020}; Theorem~\ref{thm:K} gives the
rate for the present model. Threshold resonances of one-dimensional discrete Schr\"odinger operators
were classified in \cite{ItoJensen2015,ItoJensenHalfLine2017}; for point interactions and other finite-rank
models see \cite{Yafaev2017,Hiroshima2022,LakaevAbduvayitovLakaev2026,LakaevMolecular2026}. Eigenvalues
of lattice operators with finitely supported or sign-indefinite potentials were studied in
\cite{LakaevOzdemir2016,LakaevAlladustova2021,KholmatovLakaevAlmuratov2021,AkhmadovaAlladustovaLakaev2023,AlladustovHiroshimaMuminov2024,UlashovKhamidovLakaev2024},
and further results on lattice pairs can be found in
\cite{FariaDaVeiga2002,LakaevUlashov2012,Bach2018,LakaevHolmatov2011,LakaevKhalkhuzhaevLakaev2012,LakaevBoltaev2019}.
The spectral parameter $r$ used below is standard for Jost functions of Jacobi matrices
\cite{Teschl2000,DamanikSimon2006}. That a nonzero potential on $\ZZ$ always produces an eigenvalue on at least one
side of the band is known \cite{DamanikHundertmarkKillipSimon2003}; the version we need is proved in
Proposition~\ref{prop:bounds}.

\subsection{Plan}
Section~\ref{sec:model} reduces the problem to $K=0$. Section~\ref{sec:matrix} introduces
the matrix $T(r)$ and gives the counts and the resonance criterion. Section~\ref{sec:surfaces} contains bounds
by the signs of the couplings and a description of the critical surfaces. Theorem~\ref{thm:double} is proved in
Section~\ref{sec:double}, and Theorems~\ref{thm:t} and \ref{thm:K} in Section~\ref{sec:rates}.
Section~\ref{sec:example} contains a worked example.

\section{The model and reduction to zero quasimomentum}\label{sec:model}
Two identical bosons on $\ZZ$ are described in the symmetric subspace of $\ell^2(\ZZ^2)$ by
\[
(\widehat Hf)(x_1,x_2)=\sum_{s=\pm1}\bigl[2f(x_1,x_2)-f(x_1+s,x_2)-f(x_1,x_2+s)\bigr]
+v_{\bmu}(x_1-x_2)f(x_1,x_2),
\]
where $v_{\bmu}(0)=\mu_1$, $v_{\bmu}(\pm1)=\mu_2$, $v_{\bmu}(\pm2)=\mu_3$ and $v_{\bmu}(x)=0$ for $|x|\ge3$.
The Fourier transform decomposes $\widehat H$ into a direct integral of fibres $H_{\bmu}(K)$ over the
total quasimomentum $K\in(-\pi,\pi]$ \cite{ALMM2006}. The fibre acts on even functions of the
relative coordinate $x\in\ZZ$. The kinetic energy is multiplication by $4-4c_K\cos p$ in the relative
quasimomentum $p$, and the interaction is multiplication by $v_{\bmu}(x)$ in $x$. For an even
function $f$ put $u_0=f(0)$ and $u_n=\sqrt2f(n)$, $n\ge1$. This is a unitary map onto
$\ell^2(\ZZ_{\ge0})$, and it takes $H_{\bmu}(K)$ into the Jacobi operator
\begin{equation}\label{eq:J}
\begin{pmatrix}
4+\mu_1&-2\sqrt2c_K\\
-2\sqrt2c_K&4+\mu_2&-2c_K\\
&-2c_K&4+\mu_3&-2c_K\\
&&-2c_K&4&\ddots\\
&&&\ddots&\ddots
\end{pmatrix},
\end{equation}
for which we use the same notation. The interaction has finite rank, so by Weyl's theorem \cite{ReedSimon1978}
$\sigma_{\mathrm{ess}}(H_{\bmu}(K))=[4-4c_K,4+4c_K]$. For $c_K>0$ all eigenvalues are simple, because
the off-diagonal entries do not vanish.

\begin{proposition}[Scaling]\label{prop:scaling}
Let $c=c_K>0$. Then $H_{\bmu}(K)=4(1-c)I+c\,H_{\bmu/c}(0)$. Consequently
$n_\pm(\bmu;K)=n_\pm(\bmu/c)$; an edge of $H_{\bmu}(K)$ is resonant if and only if the corresponding edge
of $H_{\bmu/c}(0)$ is; and the distance from an eigenvalue to an edge is $c$ times the corresponding
distance for $H_{\bmu/c}(0)$.
\end{proposition}
\begin{proof}
On the diagonal, $4(1-c)+c(4+\mu_j/c)=4+\mu_j$ and $4(1-c)+4c=4$; the off-diagonal entries at $K=0$
are multiplied by $c$.
\end{proof}
For $K=\pi$ the kinetic energy is the constant $4$, and the eigenvalues different from $4$ are the
numbers $4+\mu_j$ with $\mu_j\ne0$. Let $\nu_-$ and $\nu_+$ be the numbers of negative and of positive couplings
among $\mu_1,\mu_2,\mu_3$. Then
\begin{equation}\label{eq:flat}
n_-(\bmu;\pi)=\nu_-,\qquad n_+(\bmu;\pi)=\nu_+ .
\end{equation}
From now on $K=0$ unless the quasimomentum is indicated, and $H_{\bmu}=H_{\bmu}(0)$.

\section{One matrix for both edges}\label{sec:matrix}
For $r\in[-1,1]\setminus\{0\}$ put $E(r)=4-2(r+r^{-1})$ and
\begin{equation}\label{eq:T}
T(r;\bmu)=
\begin{pmatrix}
\mu_1+2r+2r^{-1}&-2\sqrt2&0\\
-2\sqrt2&\mu_2+2r+2r^{-1}&-2\\
0&-2&\mu_3+2r^{-1}
\end{pmatrix}.
\end{equation}
For $r=\pm1$ these are the matrices \eqref{eq:Tpm}. The function $E$ maps $(0,1)$ bijectively onto
$(-\infty,0)$ and $(-1,0)$ bijectively onto $(8,\infty)$, and $E(1)=0$, $E(-1)=8$. So positive $r$
describe energies below the band, and negative $r$ energies above it. The distance to the nearest edge is
\begin{equation}\label{eq:distance}
-E(r)=\frac{2(1-r)^2}{r}\quad(0<r<1),\qquad
E(r)-8=\frac{2(1+r)^2}{|r|}\quad(-1<r<0).
\end{equation}

\begin{definition}\label{def:res}
The edge $E\in\{0,8\}$ is a \emph{bounded threshold resonance} of $H_{\bmu}$ (briefly, it is \emph{resonant}) if the
equation $H_{\bmu}u=Eu$, understood entrywise, has a bounded solution that is not in
$\ell^2(\ZZ_{\ge0})$. It is a \emph{threshold eigenvalue} if there is a nonzero solution in $\ell^2(\ZZ_{\ge0})$.
\end{definition}

\begin{lemma}[Elimination of the tail]\label{lem:tail}
Let $r\in[-1,1]\setminus\{0\}$. The map
\[
q=(q_1,q_2,q_3)\ \longmapsto\ u=(q_1,q_2,q_3,\,rq_3,\,r^2q_3,\,\dots)
\]
is a bijection of $\Ker T(r;\bmu)$ onto the space of solutions of $H_{\bmu}u=E(r)u$ that are in $\ell^2$ if
$|r|<1$, and that are bounded if $|r|=1$. The space $\Ker T(r;\bmu)$ is at most one-dimensional, and
its nonzero vectors satisfy $q_3\ne0$.
\end{lemma}
\begin{proof}
For $n\ge3$ the equation reads $u_{n+1}+u_{n-1}=(r+r^{-1})u_n$. If $|r|<1$, its square summable
solutions are the multiples of $r^n$. If $r=\pm1$, its solutions are $(A+Bn)r^n$, and the bounded ones have $B=0$.
In both cases $u_n=r^{n-2}u_2$ for $n\ge2$. Put $q_j=u_{j-1}$. Since $4-E(r)=2(r+r^{-1})$, the first two rows of the
equation are the first two rows of $T(r;\bmu)q=0$. In the third row $-2u_3=-2rq_3$, so the
diagonal coefficient becomes $\mu_3+2(r+r^{-1})-2r=\mu_3+2r^{-1}$. This is the third row of $T(r;\bmu)q=0$.
If $T(r;\bmu)q=0$ and $q_3=0$, then the third row gives $q_2=0$ and the second row gives $q_1=0$. This also shows that
the kernel is at most one-dimensional.
\end{proof}

\begin{proposition}[Counts and resonances]\label{prop:count}
Let $\bmu\in\RR^3$.
\begin{enumerate}
\item $n_-(\bmu)$ is the number of negative eigenvalues of $T(1;\bmu)$, and $n_+(\bmu)$ is the number of
positive eigenvalues of $T(-1;\bmu)$, for critical couplings as well.
\item The lower edge is resonant if and only if $P_-(\bmu)=0$, and the upper edge if and only if
$P_+(\bmu)=0$. The resonance state is
\[
(q_1,q_2,q_3,q_3,q_3,\dots)\quad\text{or}\quad(q_1,q_2,q_3,-q_3,q_3,\dots),
\]
where $q$ spans the kernel of $T(1;\bmu)$ or of $T(-1;\bmu)$, respectively. No edge is a threshold eigenvalue.
\end{enumerate}
\end{proposition}
\begin{proof}

(1) For $0<|r|<1$,
\begin{equation}\label{eq:dT}
\frac{d}{dr}T(r;\bmu)=-2\diag\bigl(r^{-2}-1,\ r^{-2}-1,\ r^{-2}\bigr)<0 .
\end{equation}
The eigenvalues $\lambda_1(r)<\lambda_2(r)<\lambda_3(r)$ of $T(r;\bmu)$ are simple, since the matrix is
tridiagonal with nonzero off-diagonal entries. By \eqref{eq:dT} they are strictly decreasing on $(0,1]$ and
on $[-1,0)$. They tend to $+\infty$ as $r\downarrow0$ and to $-\infty$ as $r\uparrow0$. Hence $\lambda_j$ has a zero in
$(0,1)$ if and only if $\lambda_j(1)<0$, and a zero in $(-1,0)$ if and only if $\lambda_j(-1)>0$; in
each case the zero is unique. By Lemma~\ref{lem:tail} these zeros correspond one-to-one to the
eigenvalues of $H_{\bmu}$ below $0$ and above $8$.

(2) By Lemma~\ref{lem:tail} with $r=\pm1$, a nonzero bounded solution exists if and only if $\det T(\pm1;\bmu)=0$.
It has the stated form with $q_3\ne0$, so it is not in $\ell^2$. An $\ell^2$ solution is bounded, hence zero.
\end{proof}

\begin{remark}\label{rem:det}
For $0<|r|<1$ the matrix $T(r;0)$ is the inverse of the leading $3\times3$ block of the free resolvent $(H_0-E(r))^{-1}$:
by the computation in the proof of Lemma~\ref{lem:tail}, if $(H_0-E(r))u=(w_1,w_2,w_3,0,0,\dots)$ with $u\in\ell^2$, then $T(r;0)q=w$ for
$q=(u_0,u_1,u_2)$. Unlike the
resolvent, it has finite limits at both edges. The Fredholm determinant is
$\Delta=\det T(r;\bmu)/\det T(r;0)=p(r)/(1-r^2)$ with
$p(r)=\frac{r^3}8\det T(r;\bmu)$, a polynomial in $r$ given by
\begin{multline}\label{eq:p}
p(r)=1+\tfrac12(\mu_1+\mu_2+\mu_3)r+\bigl[\tfrac14(\mu_1\mu_2+\mu_1\mu_3+\mu_2\mu_3)-1\bigr]r^2\\
+\bigl[\tfrac18\mu_1\mu_2\mu_3+\tfrac12\mu_2\bigr]r^3+\tfrac14(\mu_1+\mu_2)\mu_3r^4+\tfrac12\mu_3r^5 .
\end{multline}
The real zeros of $p$ in $(0,1)$ and $(-1,0)$ parametrize the eigenvalues below and above the band via $E(r)$, and
$8p(1)=P_-(\bmu)$, $8p(-1)=-P_+(\bmu)$.
\end{remark}

\begin{remark}
In the momentum variable a resonance state is $\frac{q_3}{\sqrt2}\delta_{p_0}$ plus an even
trigonometric polynomial of degree at most one, where $p_0=0$ for the lower and $p_0=\pi$ for the upper edge, and
$\delta_{p_0}$ is normalized with respect to $dp/2\pi$. It belongs to the weighted space
$\sum(1+n^2)^{-s}|u_n|^2<\infty$ if and only if $s>\frac12$.
\end{remark}

\section{Signs of the couplings and critical surfaces}\label{sec:surfaces}
Write $\Lambda=\diag(\mu_1,\mu_2,\mu_3)$, $B=T(1;0)$ and $S=\diag(1,-1,1)$. Then
\begin{equation}\label{eq:edge}
T(1;\bmu)=\Lambda+B,\qquad T(-1;\bmu)=\Lambda-SBS,
\end{equation}
\begin{equation}\label{eq:B}
\langle Bq,q\rangle=2(\sqrt2q_1-q_2)^2+2(q_2-q_3)^2,\qquad q\in\RR^3 .
\end{equation}
So $B\ge0$, and $\Ker B$ is spanned by $v=(1,\sqrt2,\sqrt2)$. That all components of $v$ are nonzero will be used
several times. From $T(-r;\bmu)=-S\,T(r;-\bmu)S$ we get the symmetry
\begin{equation}\label{eq:sym}
n_+(\bmu)=n_-(-\bmu),\qquad P_+(\bmu)=-P_-(-\bmu),\qquad \Gamma_+=-\Gamma_- .
\end{equation}
It is therefore enough to prove statements for the lower edge.

\begin{proposition}[Bounds by signs]\label{prop:bounds}
Let $\bmu\ne0$.
\begin{enumerate}
\item $n_-(\bmu)\le\nu_-$, $n_+(\bmu)\le\nu_+$, and $n_-(\bmu)+n_+(\bmu)\ge1$.
\item $n_\pm(s\bmu)$ are nondecreasing functions of $s>0$. If $\bmu\in\Gamma_\pm$, then
$n_\pm(s\bmu)\ge n_\pm(\bmu)+1$ for all $s>1$.
\item If $\bmu\in\Gamma_-$ and $q$ spans $\Ker T(1;\bmu)$, then
$\langle\Lambda q,q\rangle<0$. If $\bmu\in\Gamma_+$ and $q$ spans $\Ker T(-1;\bmu)$, then
$\langle\Lambda q,q\rangle>0$.
\item If $\bmu\in\Gamma_-$, then $n_-(\bmu)\le\nu_--1$; if $\bmu\in\Gamma_+$, then $n_+(\bmu)\le\nu_+-1$.
\end{enumerate}
\end{proposition}
\begin{proof}

(1) Since $\Lambda+B\ge\Lambda$, the matrix $\Lambda+B$ has at most $\nu_-$ negative eigenvalues. Suppose that
$n_-=n_+=0$. Then $\Lambda+B\ge0$ and $\Lambda-SBS\le0$. Testing the first inequality with $v$ and the
second with $Sv$ gives $\langle\Lambda v,v\rangle\ge0$ and $\langle\Lambda v,v\rangle\le0$. So the nonnegative matrix
$\Lambda+B$ has zero quadratic form at $v$. Hence $(\Lambda+B)v=0$, so $\Lambda v=0$ and $\bmu=0$.

(3) If $(\Lambda+B)q=0$, then $\langle\Lambda q,q\rangle=-\langle Bq,q\rangle\le0$. If this is zero, then
$Bq=0$, $q$ is a multiple of $v$, and $\Lambda v=0$, a contradiction.

(2) The matrix $s\Lambda+B=s(\Lambda+s^{-1}B)$ has as many negative eigenvalues as
$\Lambda+s^{-1}B$, and this number does not decrease in $s$ because $B\ge0$. If $\bmu\in\Gamma_-$, the simple zero eigenvalue
of $\Lambda+B$ has derivative $\langle\Lambda q,q\rangle/|q|^2<0$ along $s\Lambda+B$ at $s=1$. So one more eigenvalue is
negative for $s>1$ close to $1$, and then for all $s>1$ by monotonicity.

(4) By (2) and (1), $n_-(\bmu)+1\le n_-(2\bmu)\le\nu_-$.
\end{proof}
Since $n_\pm(\bmu;K)=n_\pm(\bmu/c_K)$, part (2) says that the numbers of eigenvalues do not decrease
when $|K|$ grows, and that they increase at once if one starts from a resonance.

\begin{proposition}[Critical surfaces]\label{prop:surfaces}
The surface $\Gamma_-$ consists of three smooth connected unbounded sheets, and its complement of four
connected components, on which $n_-=0,1,2,3$. On the sheet between the components with $n_-=k$ and
$n_-=k+1$ one has $n_-=k$. Explicitly, let
$D=(\mu_1+4)(\mu_2+4)-8$. On $\Gamma_-$ one has $D\ne0$, and $\Gamma_-$ is the graph
\begin{equation}\label{eq:Z}
\mu_3=Z(\mu_1,\mu_2)=-2+\frac{4(\mu_1+4)}{D(\mu_1,\mu_2)},\qquad D\ne0 .
\end{equation}
If $D\ne0$, then $n_-(\bmu)=i+1$ for $\mu_3<Z$ and $n_-(\bmu)=i$ for $\mu_3\ge Z$, where
$i=1$ if $D<0$, $i=0$ if $D>0$, $\mu_1>-4$, and $i=2$ if $D>0$, $\mu_1<-4$. The corresponding
statements for $\Gamma_+$ and $n_+$ follow from \eqref{eq:sym}.
\end{proposition}
\begin{proof}
Write $\bmu=\eta+s(1,1,1)$ with $\eta_1+\eta_2+\eta_3=0$. Then $T(1;\bmu)=T(1;\eta)+sI$. The eigenvalues
$\lambda_1(\eta)<\lambda_2(\eta)<\lambda_3(\eta)$ of $T(1;\eta)$ are simple, hence real
analytic in $\eta$. So $\Gamma_-$ is the union of the three disjoint graphs $s=-\lambda_j(\eta)$ over a plane, and its
complement consists of the four connected regions between and outside them. On the graph
$s=-\lambda_{k+1}(\eta)$ exactly $k$ eigenvalues of $T(1;\bmu)$ are negative, and crossing it changes this number by one.
Expanding along the last row, $P_-=D(\mu_3+2)-4(\mu_1+4)$. If $D=0$, then $\mu_1\ne-4$ and $P_-\ne0$; this gives
\eqref{eq:Z}. The number $i$ is the number of negative eigenvalues of the leading $2\times2$ block of
$T(1;\bmu)$, and the Schur complement of this block is $\mu_3-Z$. The last formula follows from the
inertia formula \cite{Haynsworth1968}.
\end{proof}
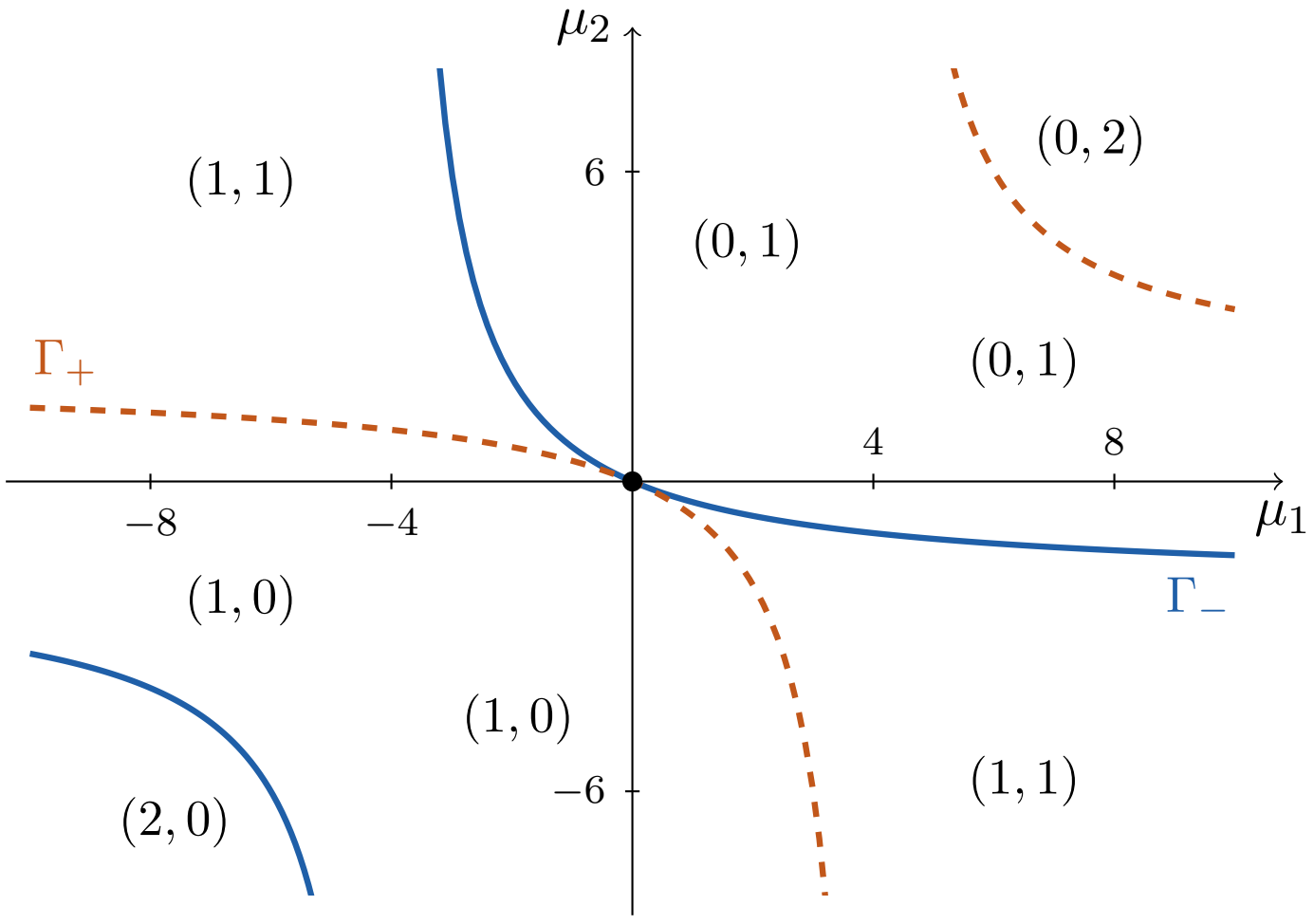
\begin{figure}[ht]
\centering
\begin{tikzpicture}[x=0.42cm,y=0.36cm]
\draw[->] (-10.4,0)--(10.8,0) node[below] {$\mu_1$};
\draw[->] (0,-8.4)--(0,8.8) node[left] {$\mu_2$};
\foreach \k in {-8,-4}{\draw (\k,.15)--(\k,-.15) node[below,font=\scriptsize]{$\k$};}
\foreach \k in {4,8}{\draw (\k,-.15)--(\k,.15) node[above,font=\scriptsize]{$\k$};}
\foreach \k in {-6,6}{\draw (.12,\k)--(-.12,\k) node[left,font=\scriptsize]{$\k$};}
\begin{scope}\clip (-10,-8) rectangle (10,8);
\draw[cA,very thick] plot[domain=-10:-4.2,samples=80] (\x,{-2*\x/(\x+4)});
\draw[cA,very thick] plot[domain=-3.8:10,samples=120] (\x,{-2*\x/(\x+4)});
\draw[cB,very thick,dashed] plot[domain=-10:3.8,samples=120] (\x,{2*\x/(\x-4)});
\draw[cB,very thick,dashed] plot[domain=4.2:10,samples=80] (\x,{2*\x/(\x-4)});
\end{scope}
\fill (0,0) circle[radius=2pt];
\node[font=\small,fill=white,inner sep=1pt] at (-7.6,-6.6) {$(2,0)$};
\node[font=\small,fill=white,inner sep=1pt] at (7.6,6.6) {$(0,2)$};
\node[font=\small,fill=white,inner sep=1pt] at (-6.5,-2.3) {$(1,0)$};
\node[font=\small,fill=white,inner sep=1pt] at (6.5,2.3) {$(0,1)$};
\node[font=\small,fill=white,inner sep=1pt] at (-6.5,5.8) {$(1,1)$};
\node[font=\small,fill=white,inner sep=1pt] at (6.5,-5.8) {$(1,1)$};
\node[font=\small,fill=white,inner sep=1pt] at (-1.9,-4.6) {$(1,0)$};
\node[font=\small,fill=white,inner sep=1pt] at (1.9,4.6) {$(0,1)$};
\node[cA,font=\small] at (9.4,-2.3) {$\Gamma_-$};
\node[cB,font=\small] at (-9.4,2.3) {$\Gamma_+$};
\end{tikzpicture}
\caption{The slice $\mu_3=0$ at $K=0$. Solid: $\Gamma_-$, where $\mu_1\mu_2+2\mu_1+4\mu_2=0$;
dashed: $\Gamma_+=-\Gamma_-$. The pairs are $(n_-,n_+)$. The curves touch at the origin and have no other
common point: two couplings are not enough for two resonant edges.}
\label{fig:slice}
\end{figure}

\section{Two resonant edges: proof of Theorem~\ref{thm:double}}\label{sec:double}
Put $m=\mu_1\mu_2\mu_3$, $e=\mu_1\mu_2+2\mu_1\mu_3+2\mu_2\mu_3$ and
$\ell=\mu_1+2\mu_2+2\mu_3$, so that $P_\mp=m\pm2e+4\ell$. Thus $\bmu$ is doubly resonant if and only if
\begin{equation}\label{eq:two}
m+4\ell=0,\qquad e=0 .
\end{equation}
We use the identity
\begin{equation}\label{eq:e}
e=-2\bigl(\mu_2^2+2\mu_2\mu_3+2\mu_3^2\bigr)=-2\bigl((\mu_2+\mu_3)^2+\mu_3^2\bigr)\qquad\text{if }\ell=0 .
\end{equation}

\subsection{The curves}
Let $\bmu\neq0$ satisfy \eqref{eq:two}. If one of the couplings were zero, then $m=0$, hence $\ell=0$, and
\eqref{eq:e} with $e=0$ would give $\mu_2=\mu_3=0$ and $\mu_1=0$. So all couplings are nonzero. Put $X=1/\mu_1$,
$Y=1/\mu_2$, $Z=1/\mu_3$. Dividing \eqref{eq:two} by $m$ we get
\[
1+4(YZ+2XZ+2XY)=0,\qquad 2X+2Y+Z=0 .
\]
Eliminating $X=-Y-\frac12Z$ from the first equation gives the ellipse
\begin{equation}\label{eq:ellipse}
Y^2+(Y+Z)^2=\tfrac14 .
\end{equation}
With $2Y=\sin\theta$ and $2(Y+Z)=\cos\theta$ we obtain
\begin{equation}\label{eq:inverse}
\frac1{\mu_1}=-\frac{\sin\theta+\cos\theta}4,\qquad
\frac1{\mu_2}=\frac{\sin\theta}2,\qquad
\frac1{\mu_3}=\frac{\cos\theta-\sin\theta}2 .
\end{equation}
Conversely, every point of the ellipse with $XYZ\ne0$ gives a doubly resonant coupling. The product $XYZ$ vanishes at the six
values of $\theta$ excluded in \eqref{eq:curve}. They divide the ellipse into six arcs, on which the signs of the couplings are
constant; see Table~\ref{tab:arcs}. Each mixed sign pattern occurs once. This proves (1). The
inequalities in (4) follow from \eqref{eq:inverse}.

\subsection{The counts}
By Proposition~\ref{prop:bounds}, $n_-\le\nu_--1$, $n_+\le\nu_+-1$ and $n_-+n_+\ge1$ at a nonzero doubly resonant
coupling. All couplings are nonzero, so $(\nu_--1)+(\nu_+-1)=1$. Hence equality holds in all three
relations, that is, $(n_-,n_+)=(\nu_--1,\nu_+-1)$. This proves (2).
\begin{table}[ht]
\centering
\caption{The six curves of doubly resonant couplings.}\label{tab:arcs}
\renewcommand{\arraystretch}{1.35}
\begin{tabular}{cccc}
\toprule
$\theta$ & signs of $(\mu_1,\mu_2,\mu_3)$ & $(n_-,n_+)$ & example\\
\midrule
$(0,\frac\pi4)$ & $(-,+,+)$ & $(0,1)$ & $(-\frac{20}{7},\frac{10}{3},10)$\\
$(\frac\pi4,\frac{3\pi}4)$ & $(-,+,-)$ & $(1,0)$ & $(-4,2,-2)$\\
$(\frac{3\pi}4,\pi)$ & $(+,+,-)$ & $(0,1)$ & $(20,\frac{10}{3},-\frac{10}{7})$\\
$(\pi,\frac{5\pi}4)$ & $(+,-,-)$ & $(1,0)$ & $(\frac{20}{7},-\frac{10}{3},-10)$\\
$(\frac{5\pi}4,\frac{7\pi}4)$ & $(+,-,+)$ & $(0,1)$ & $(4,-2,2)$\\
$(\frac{7\pi}4,2\pi)$ & $(-,-,+)$ & $(1,0)$ & $(-20,-\frac{10}{3},\frac{10}{7})$\\
\bottomrule
\end{tabular}
\end{table}
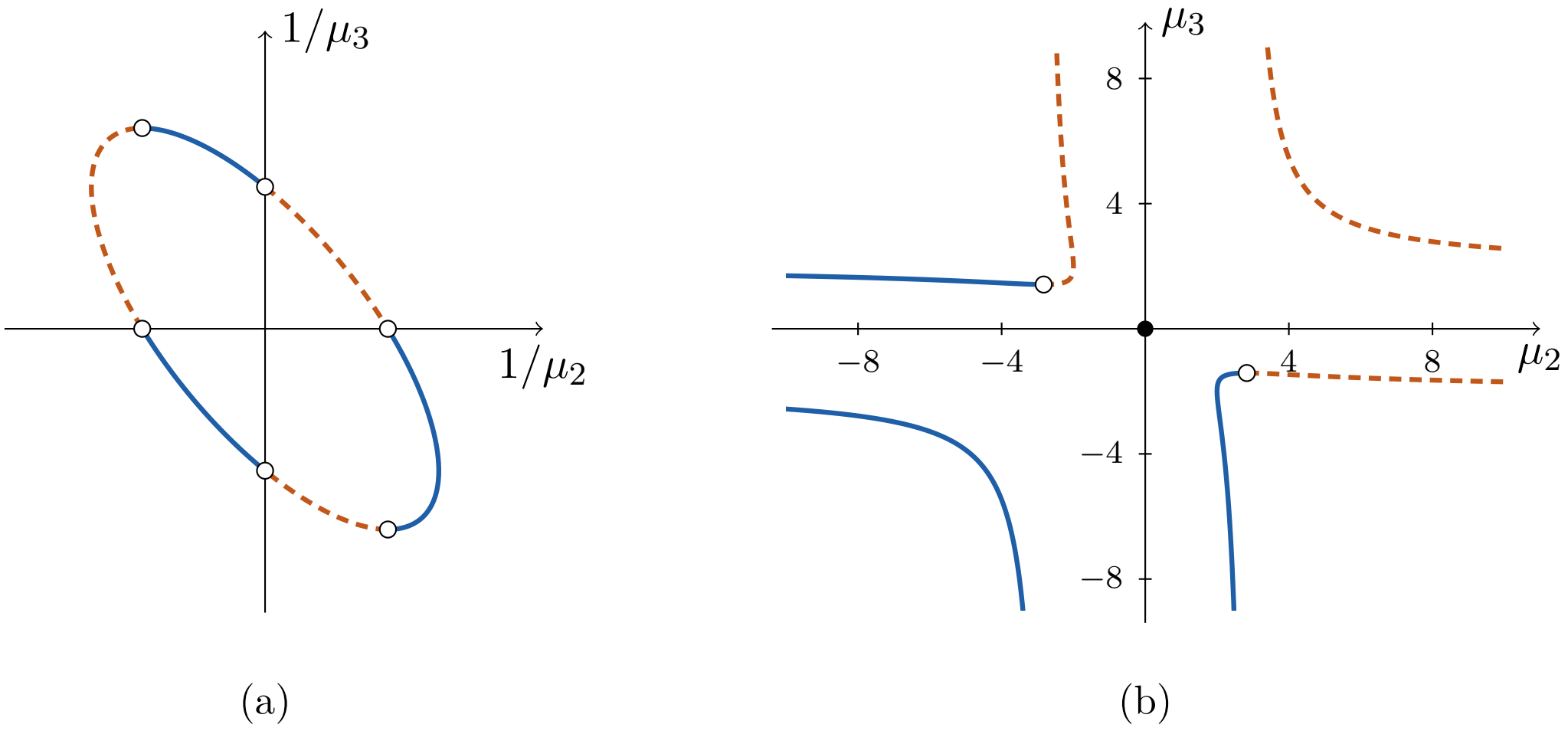
\begin{figure}[ht]
\centering
\begin{tikzpicture}
\begin{scope}[x=3.0cm,y=2.45cm]
\draw[->] (-.75,0)--(.8,0) node[below]{$1/\mu_2$};
\draw[->] (0,-1.0)--(0,1.05) node[right]{$1/\mu_3$};
\foreach \a/\b in {45/135,180/225,315/360}{\draw[cA,very thick] plot[domain=\a:\b,samples=50] ({sin(\x)/2},{(cos(\x)-sin(\x))/2});}
\foreach \a/\b in {0/45,135/180,225/315}{\draw[cB,very thick,densely dashed] plot[domain=\a:\b,samples=50] ({sin(\x)/2},{(cos(\x)-sin(\x))/2});}
\foreach \a in {0,45,135,180,225,315}{\filldraw[fill=white,draw=black] ({sin(\a)/2},{(cos(\a)-sin(\a))/2}) circle[radius=2pt];}
\node[font=\small] at (0,-1.32) {(a)};
\end{scope}
\begin{scope}[shift={(7.6,0)},x=.31cm,y=.27cm]
\draw[->] (-10.4,0)--(11,0) node[below]{$\mu_2$};
\draw[->] (0,-9.4)--(0,9.8) node[right]{$\mu_3$};
\foreach \k in {-8,-4,4,8}{\draw (\k,.2)--(\k,-.2) node[below,font=\scriptsize]{$\k$};\draw (.18,\k)--(-.18,\k) node[left,font=\scriptsize]{$\k$};}
\begin{scope}\clip (-10,-9) rectangle (10,9);
\foreach \a/\b in {48/135,191/222,315/349}{\draw[cA,very thick] plot[domain=\a:\b,samples=70] ({2/sin(\x)},{2/(cos(\x)-sin(\x))});}
\foreach \a/\b in {11/42,135/169,228/315}{\draw[cB,very thick,densely dashed] plot[domain=\a:\b,samples=70] ({2/sin(\x)},{2/(cos(\x)-sin(\x))});}
\end{scope}
\foreach \a in {135,315}{\filldraw[fill=white,draw=black] ({2/sin(\a)},{2/(cos(\a)-sin(\a))}) circle[radius=2pt];}
\fill (0,0) circle[radius=2pt];
\node[font=\small] at (0,-11.98) {(b)};
\end{scope}
\end{tikzpicture}
\caption{The doubly resonant couplings at $K=0$: (a) the ellipse
\eqref{eq:ellipse} with six points removed; (b) the projection of the same six curves to
the $(\mu_2,\mu_3)$-plane. Solid: $(n_-,n_+)=(1,0)$; dashed:
$(n_-,n_+)=(0,1)$. In (b) the curves lie on four branches; two of the branches are
interrupted at the points $\pm(2\sqrt2,-\sqrt2)$ (circles), where
$|\mu_1|\to\infty$. The dot is the isolated point $\bmu=0$.}
\label{fig:curve}
\end{figure}

\subsection{Transversality}
At any nonzero point of $\Dbl$ the change to $(X,Y,Z)$ is a local
diffeomorphism. Replacing $P_-,P_+$ by their sum and difference and
dividing by $m\ne0$ preserves the rank of the differential on their
common zero set. One resulting equation is the plane $2X+2Y+Z=0$.
On that plane the other equation becomes
$1-4[Y^2+(Y+Z)^2]=0$. Its differential in $(Y,Z)$ vanishes only
at $(0,0)$, which is not on the ellipse. Thus the two original
gradients are independent everywhere on the six curves.
This proves (3).

At the origin $\nabla P_-=\nabla P_+=4(1,2,2)\neq0$, so the surfaces are smooth and tangent there. The proof of
Theorem~\ref{thm:double} is complete. \qed

\subsection{Consequences}

\begin{corollary}\label{cor:four}
Let $\bmu^0\ne0$ be doubly resonant and $j_\pm=n_\pm(\bmu^0)$. Near $\bmu^0$ the surfaces $\Gamma_-$ and $\Gamma_+$ divide
the space into four regions, on which $(n_-,n_+)$ equals $(j_-,j_+)$, $(j_-+1,j_+)$, $(j_-,j_++1)$
and $(j_-+1,j_++1)$.
\end{corollary}
\begin{proof}
By transversality the two eigenvalues that vanish at $\bmu^0$ can be taken as two of the local coordinates.
The other eigenvalues of $T(\pm1;\bmu)$ keep their signs. Now use Proposition~\ref{prop:count}.
\end{proof}

\begin{corollary}[Interactions of zero spatial sum]\label{cor:weak}
Let $h\in\RR^3\setminus\{0\}$ satisfy $h_1+2h_2+2h_3=0$, and put
\[
 A=(h_2+h_3)^2+h_3^2>0,\qquad M=h_1h_2h_3 .
\]
For $t>0$ and every $K$, the numbers of exterior eigenvalues for
$\bmu=th$ are
\[
 (n_-,n_+)=
 \begin{cases}
 (2,1),&tM>4c_K A,\\
 (1,2),&tM<-4c_K A,\\
 (1,1),&|tM|\le4c_K A .
 \end{cases}
\]
For $c_K>0$ equality $|tM|=4c_K A$ gives a resonance at the
lower edge if $M>0$ and at the upper edge if $M<0$.
\end{corollary}
\begin{proof}
For $c_K>0$ put $s=t/c_K$. By \eqref{eq:e},
\[
 P_-(sh)=s^2(sM-4A),\qquad P_+(sh)=s^2(sM+4A).
\]
For small $s>0$ the two nonzero eigenvalues of each free endpoint
matrix retain their signs. The displayed determinants therefore give
one exterior eigenvalue on each side. If $M=0$ neither count changes.
Otherwise precisely one determinant vanishes on the positive ray,
at $s=4A/|M|$. Its zero is simple. At this point the threshold
solution does not contribute to the count, and beyond it the
corresponding count increases by one by Proposition~\ref{prop:bounds}.
For $c_K=0$ apply \eqref{eq:flat} and observe that $h$ has both
signs. Negative $t$ is covered by replacing $h$ by $-h$.
\end{proof}

\begin{corollary}[The bound state]\label{cor:cubic}
Let $\bmu\neq0$ be doubly resonant. The only eigenvalue of $H_{\bmu}$ outside the essential spectrum is
$E=4-2(r+r^{-1})$, where $r$ is the unique zero in $(-1,1)$ of the cubic polynomial
\begin{equation}\label{eq:cubic}
1+\tfrac12(\mu_1+\mu_2+\mu_3)\,r+\tfrac14(\mu_1\mu_2+\mu_1\mu_3+\mu_2\mu_3)\,r^2-\tfrac12\mu_3\,r^3 .
\end{equation}
\end{corollary}
\begin{proof}
By Remark~\ref{rem:det}, $p(1)=p(-1)=0$. So $p(r)=(1-r^2)s(r)$ with a cubic polynomial $s$, and comparing the
coefficients of $1$, $r$, $r^2$ and $r^5$ in \eqref{eq:p} gives \eqref{eq:cubic}. The zeros of $p$ in
$(-1,1)$ parametrize the eigenvalues via $E(r)$, and by Theorem~\ref{thm:double}(2) there is exactly one.
\end{proof}
With $\tau=\tan(\theta/2)$ the parametrization \eqref{eq:curve} becomes rational:
\[
\bmu=(1+\tau^2)\Bigl(\frac{4}{\tau^2-2\tau-1},\ \frac1\tau,\ -\frac{2}{\tau^2+2\tau-1}\Bigr).
\]
In the coordinates $(\mu_2,\mu_3)$ the image of the punctured ellipse \eqref{eq:ellipse} lies on the quartic
$\mu_2^2\mu_3^2=4(\mu_2^2+2\mu_2\mu_3+2\mu_3^2)$ of Figure~\ref{fig:curve}(b).

\section{Rates: proof of Theorems~\ref{thm:t} and \ref{thm:K}}\label{sec:rates}
\begin{proof}[Proof of Theorem~\ref{thm:t}]
\emph{The case $K=0$.} Let $r_0=1$ for the lower and $r_0=-1$ for the upper edge. The matrix $T(r;\bmu+th)$ is real
analytic near $(r,t)=(r_0,0)$, and zero is a simple eigenvalue of $T(r_0;\bmu)$ with the unit eigenvector $q$. By analytic
perturbation theory \cite{Kato1995} it continues to a simple analytic eigenvalue $\lambda(r,t)$, while the other two
eigenvalues stay away from zero. Since the derivative \eqref{eq:dT} at $r=\pm1$ is $\diag(0,0,-2)$,
\[
\partial_r\lambda(r_0,0)=-2q_3^2,\qquad \partial_t\lambda(r_0,0)=h_1q_1^2+h_2q_2^2+h_3q_3^2=\alpha .
\]
By Lemma~\ref{lem:tail}, $q_3\ne0$. So the zero set of $\lambda$ near $(r_0,0)$ is the graph of an analytic function
\begin{equation}\label{eq:rt}
r(t)=r_0+\frac{\alpha}{2q_3^2}\,t+O(t^2).
\end{equation}
By Lemma~\ref{lem:tail}, $E(r(t))$ is an eigenvalue outside the essential spectrum if and only if $|r(t)|<1$, that is,
$t\alpha<0$ for $r_0=1$ and $t\alpha>0$ for $r_0=-1$. By \eqref{eq:distance} its distance from the edge is
$2(r(t)-r_0)^2(1+O(t))=\alpha^2t^2/(2q_3^4)+O(|t|^3)$.

\emph{The general case.} By Proposition~\ref{prop:scaling} the distance for $H_{\bmu+th}(K)$ is $c$ times the distance for
$H_{\bmu/c+(t/c)h}(0)$. Replacing $t$ by $t/c$ and multiplying by $c$ we get \eqref{eq:tlaw}.
\end{proof}
The number $\alpha$ is, up to a nonzero factor, the derivative of $P_\mp$ in the direction $h$. So $\alpha\ne0$
means that the path $\bmu+th$ crosses the critical surface transversally.

\begin{example}[On-site interaction]
Let $\bmu=0$, $K=0$ and $h=(1,0,0)$. Then $q=v/\sqrt5$, $\alpha=\frac15$, $q_3^2=\frac25$, and \eqref{eq:tlaw} gives the
distance $t^2/8+O(|t|^3)$. The exact eigenvalue is $4+\sgn(t)\sqrt{16+t^2}$, at distance
$\sqrt{16+t^2}-4=t^2/8+O(t^4)$.
\end{example}
\begin{proof}[Proof of Theorem~\ref{thm:K}]
A change of $K$ is a change of the couplings along a ray: by Proposition~\ref{prop:scaling},
$H_{\bmu}(K)$ corresponds to the couplings $\bmu/c_K=(1+t)\bmu$ at $K=0$, where
\[
t=\frac1{c_K}-1=\frac{K^2}8+O(K^4)>0 .
\]
We apply Theorem~\ref{thm:t} at $K=0$ with $h=\bmu$. Here $\alpha=\langle\Lambda q,q\rangle$, and by
Proposition~\ref{prop:bounds}(3) it is negative at the lower and positive at the upper edge. So $\delta=|\alpha|>0$, and
in both cases the eigenvalue exists for $t>0$. Its distance from the edge is
\[
c_K\Bigl(\frac{\delta^2}{2q_3^4}t^2+O(t^3)\Bigr)=\frac{\delta^2}{128\,q_3^4}K^4+O(K^6).
\]
Let both edges of $H_{\bmu}(0)$ be resonant. By Theorem~\ref{thm:double}, all couplings are nonzero and
$n_-(\bmu)+n_+(\bmu)=1$. For $0<|K|<\pi$ we have $1/c_K>1$, and Proposition~\ref{prop:bounds}(2) gives
$n_\pm(\bmu;K)\ge n_\pm(\bmu)+1$. So there are at least three eigenvalues outside the essential spectrum, and by
Proposition~\ref{prop:bounds}(1) at most $\nu_-+\nu_+=3$. For $K=\pi$ use \eqref{eq:flat}.
\end{proof}

\begin{remark}\label{rem:K0}
Let $\bmu\ne0$ and let an edge of $H_{\bmu}(K_0)$ be resonant for some $K_0\in(0,\pi)$. Put $c_0=c_{K_0}$, let $q$ be a unit vector in the kernel
of $T(\pm1;\bmu/c_0)$, and let $\delta=|\langle\Lambda q,q\rangle|/c_0$. The same argument with
$t=c_0/c_K-1$ shows that an eigenvalue appears near this edge when $|K|$ increases through $K_0$, at distance
\[
\frac{\delta^2\sin^2(K_0/2)}{8c_0\,q_3^4}\,(|K|-K_0)^2+O\bigl(||K|-K_0|^3\bigr),
\]
and there is none for $|K|<K_0$ close to $K_0$. The law is quadratic for $K_0\ne0$ and of fourth order for $K_0=0$, because $c_K$ is stationary at $K=0$.
\end{remark}

\subsection{Tangential changes of the interaction}
The determinant also gives the rate when the first variation
in Theorem~\ref{thm:t} vanishes. Let $p(r;\bmu)$ be the polynomial
in \eqref{eq:p}.

\begin{proposition}[Order of contact]\label{prop:order}
Fix $c=c_K>0$ and a real analytic path $\bmu(t)$.
Suppose $r_0\in\{1,-1\}$ and
\[
 p(r_0;\bmu(t)/c)=a t^j+O(t^{j+1}),\qquad a\ne0,\quad j\ge1 .
\]
Then $b=\partial_r p(r_0;\bmu(0)/c)\ne0$.
For sufficiently small $t\ne0$ there is an exterior eigenvalue
near the corresponding edge exactly when $r_0 a t^j/b>0$.
It is unique there and its distance from that edge is
\[
 2c(a/b)^2 t^{2j}+O(|t|^{2j+1}).
\]
\end{proposition}
\begin{proof}
At $r_0$ the vanishing matrix eigenvalue is simple with derivative
$-2q_3^2\ne0$ for a real unit kernel vector $q$. The other two
eigenvalues and $r_0^3/8$ are nonzero, so $b\ne0$. The implicit
function theorem and expansion in $r$ give the unique nearby root
$r(t)=r_0-(a/b)t^j+O(t^{j+1})$. The sign condition is precisely
$|r(t)|<1$ for small nonzero $t$. Apply \eqref{eq:distance} and
Proposition~\ref{prop:scaling}.
\end{proof}

\begin{corollary}[Equal leading distances at the free point]\label{cor:quartic}
For $h,A$ as in Corollary~\ref{cor:weak}, fix $c=c_K>0$ and let
$d_-(t)$ and $d_+(t)$ be the distances of the emerging levels
from the lower and upper edges for $\bmu=th$. Then
\[
 d_\pm(t)=\frac{A^2}{8c^3}\,t^4+O(|t|^5).
\]
\end{corollary}
\begin{proof}
At either endpoint $p(r_0;th/c)=-At^2/(2c^2)+O(t^3)$ by
\eqref{eq:p} and the two determinant identities above.
Since $p(r;0)=1-r^2$, we have $b=-2r_0$. The sign condition in
Proposition~\ref{prop:order} holds for both signs of $t$.
\end{proof}
The expansion is for fixed $K$. The exact scaling variable $t/c_K$
explains why it is not uniform as $|K|\to\pi$.

\section{An example}\label{sec:example}
Take $\theta=\pi/2$, that is,
\[
\bmu=(-4,2,-2),
\]
attraction on the same site and at distance two, repulsion at distance one. The cubic
\eqref{eq:cubic} is $r^3-r^2-2r+1$. Its zeros are $-2\cos(2\pi j/7)$, $j=1,2,3$, and the one in
$(-1,1)$ is $r=2\cos(3\pi/7)\approx0.44504$. So the pair at rest has the single bound state
\[
E=4-2(r+r^{-1})\approx-1.38404
\]
and a resonance at each of the edges $0$ and $8$. The kernels of $T(1;\bmu)$ and $T(-1;\bmu)$ are spanned
by $(1,0,-\sqrt2)$ and $(1,-2\sqrt2,\sqrt2)$, and the bounded solutions are
\[
(1,0,-\sqrt2,-\sqrt2,\dots),\qquad (1,-2\sqrt2,\sqrt2,-\sqrt2,\sqrt2,\dots).
\]
The leading terms from Theorem~\ref{thm:K} coincide at the two edges. 
$\delta^2/q_3^4=(4+4)^2/2^2=16$ at the lower edge and $(-4+16-4)^2/2^2=16$ at the upper
edge (these ratios do not depend on the normalization of $q$). Hence, as $K\to0$,
\[
\operatorname{dist}=\tfrac18K^4+O(K^6)
\]
for both new eigenvalues. The original level remains below the lower edge, so there are
two levels below the band and one above it. Table~\ref{tab:num}
uses the real roots of $p(r;\bmu/c_K)$ in $(-1,1)$.
For each root we evaluated $4-2c_K(r+r^{-1})$ and computed the
edge distance as $2c_K(1-|r|)^2/|r|$ to avoid cancellation.
\begin{table}[ht]
\centering
\caption{$\bmu=(-4,2,-2)$: distances of the two weakly bound states from the edges,
divided by $K^4$, and the lowest eigenvalue. The limit of the second and third columns
is $1/8$.}\label{tab:num}
\begin{tabular}{cccc}
\toprule
$K$ & lower edge & upper edge & lowest eigenvalue\\
\midrule
$0.8$ & $0.0851$ & $0.0669$ & $-1.17685$\\
$0.4$ & $0.1113$ & $0.0992$ & $-1.33045$\\
$0.2$ & $0.1212$ & $0.1169$ & $-1.37053$\\
$0.1$ & $0.1240$ & $0.1228$ & $-1.38066$\\
\bottomrule
\end{tabular}
\end{table}

\section*{Statements and Declarations}

\noindent\textbf{Funding.} This work was supported by the Ministry of
Higher Education, Science and Innovations of the Republic of Uzbekistan
(Grant No.~FL-9524115052).

\noindent\textbf{Competing interests.} The authors declare that they
have no competing interests.

\noindent\textbf{Data availability.} The numerical values in Table~\ref{tab:num} can be
reproduced from \eqref{eq:p} by the procedure in Section~\ref{sec:example}.

\noindent\textbf{Author contributions.} All authors contributed equally
to the conception of the study, the proofs, and the writing of the
manuscript, and all authors read and approved the final manuscript.

\noindent\textbf{Use of artificial intelligence.}
Claude (Anthropic) and ChatGPT (OpenAI) were used to explore
formulations and proofs, revise the text, prepare figures from
explicit formulas, and perform symbolic and numerical checks.
The authors take responsibility for the content of the manuscript.

\end{document}